\documentclass[ 
superscriptaddress,
 amsmath,amssymb,
 reprint,aps, 
pra,
]{revtex4-2}

\usepackage{graphicx}
\usepackage{dcolumn}
\usepackage{bm}

\usepackage{placeins}
\usepackage{hyperref}

\usepackage{mathrsfs}
\usepackage{amsmath}
\usepackage{xcolor}
\begin{document}


\title{\textbf{Observation of Conditional Hydrodynamic Brownian Motion} 
}%

\author{Jason Boynewicz}
 \email{jrb8338@my.utexas.edu}
\author{Michael C. Thumann}%
\author{Mark G. Raizen}
\affiliation{Department of Physics, The University of Texas at Austin, Austin, TX 78712, USA}

\begin{abstract}
    We present experimental results for the dynamics of a non-Markovian Langevin system conditioned at multiple moments. By sub-sampling an equilibrium trajectory for specific velocities at multiple moments in time, we observe and mathematically describe the non-equilibrium relaxation of both a Brownian probe particle and its surrounding bath. We derive the necessary theoretical expressions to compute the mutual information between the history of a non-Markovian Langevin process and its future statistics. At the center of this analysis is the cross correlation between the thermal force and velocity of the Brownian particle. The resulting formalism is then applied to experimental data for a Brownian particle in an incompressible Newtonian fluid. The presented results should prove useful for the development of more sophisticated control protocols in non-Markovian environments and help explore stochastic environments in systems with more complex rheology.
\end{abstract}

 \maketitle

\section{Introduction}
With historical origins in the study of diffusion \cite{einstein_uber_1905, sutherland_lxxv_1905, perrin_mouvement_1909} and electronic noise \cite{nyquist_thermal_1928}, stochastic modeling of physical phenomena has proven critical for theoretical and empirical developments across the current scientific and engineering landscape. The key phenomenology behind this development has been the Langevin equation \cite{langevin_sur_1908}, taking the form
\begin{align}
    m \ddot{x} &= - \gamma \dot{x} + R(t), \\
    \langle R(&t_1)R(t_2) \rangle = 2k_BT\gamma\delta(t_1-t_2).
\end{align}
In this representation, $m$ represents the inertia of the system, $x$ is the stochastic observable we are tracking, $\gamma$ is a damping constant, and $R(t)$ is a stochastic thermal force characterized by a delta correlated autocorrelation function. \par
Through the insights of Kubo \cite{kubo_fluctuation-dissipation_1966}, the above phenomenology has been extended to non-Markovian systems characterized by more complex dissipative kernels. The result is the celebrated fluctuation-dissipation theorems, which relate the structure of the dissipation of a linear system to the color of the thermal force agitating the system. Such non-Markovian dynamics can be understood as a coarse-graining of the full system over hidden degrees of freedom \cite{strasberg_non-markovianity_2019, esposito_stochastic_2012}. If one had access to all of these hidden degrees of freedom, then they could model the dynamics in a time-local way. Without access, the coarse-grained dynamics appear to depend on the full history of the system. This lack of time-locality presents significant challenges for theoretical developments and technical control. Indeed, in the field of open quantum systems, there have been many efforts to understand and control non-Markovian systems for applications in quantum computing \cite{reich_exploiting_2015,zhang_learning_2025,rebentrost_optimal_2009, cui_optimal_2008}. In classical systems, there has been much theoretical work to describe non-Markovian stochastic processes \cite{hanggi_note_1978, hanggi_time_1977, grabertMicrodynamicsTimeevolutionMacroscopic1977, grabertMicrodynamicsTimeevolutionMacroscopic1978}. In experiments, non-Markovian memory kernels have proven essential for the description of anomalous diffusion processes \cite{mckinley_transient_2009} and stochastic thermodynamics with memory \cite{debiossac_thermodynamics_2020, debiossac_non-markovian_2022, loos_universal_2024, ginot_energy_2025, ginot_barrier_2022, gomez-solano_energy_2024, darabiStochasticEnergeticsColloidal2023, ferrerFirstpassageTimeDistribution2026}. Such systems are usually studied assuming an ensemble average of initial conditions. This allows description of equilibrium phenomena and the average behavior of a system. Often, the ability to study sub-ensembles or specific initial conditions have been technically limited.\par
Recent technical advancements have probed these stochastic models with access to the velocity degree of freedom. In particular, the development of optical tweezers \cite{ashkin_observation_1986}, along with back focal plane tracking \cite{denk_optical_1990, svoboda_direct_1993} have helped realize the modern field of stochastic thermodynamics. 
Optimization of these particle tracking methods has also lead to observation of the ballistic regime of a Brownian particle \cite{li_measurement_2010}. This fine resolution has confirmed the Maxwell-Boltzmann distribution of a particle in both air and liquids \cite{li_brownian_2013, mo_testing_2015}, models for Brownian motion in Newtonian and viscoelastic fluids \cite{franosch_resonances_2011, huang_direct_2011, mo_highly_2019, hammond_direct_2017}, tests of stochastic thermodynamics and control \cite{hoang_experimental_2018, baldovinOptimalControlLevitated2025a}, and allowed for applications in micro-rheology \cite{madsen_ultrafast_2021, watson_rotational_2022}. It has also allowed for experimental access to the initial conditions of these systems. By post-processing equilibrium time series, such access has demonstrated transient super-ballistic scalings of the mean squared displacement (MSD) for particles in different baths \cite{duplat_superdiffusive_2013, boynewicz_observation_2026}. \par 
For a non-Markovian system, conditioning on the past history of the system provides more information to generate more accurate predictions for the future trajectory of the particle. This should present itself in the modification of the system's future statistics. Indeed, exactly such a result was shown in \cite{murugaExtractionWorkHidden2026}, where the authors were able to extract more work out of a bath by conditioning the system at multiple moments. The authors demonstrate that conditioning the state of the particle at multiple moments of time also yields a nontrivial state of the surrounding bath. An information theoretic description of this multiple conditioning has been established for general non-Markovian processes \cite{leightonDecomposingNonMarkovianHistory2025, leightonTractableModelTunable2025}. Complementary recent work has derived fluctuation-response relations for non-Markovian jump processes by studying how individual transitions affect future observables across different event histories \cite{zhengMemoryHiddenResponse2026}. Furthermore, there have been investigations into transient effects of nonequilibrium bath preparation states \cite{hynes_transient_1973}. Nevertheless, the ubiquity of the Langevin formalism and relative lack of attention placed on history-dependent motion of these systems justify further study. We begin this process by considering how conditioning a stochastic trajectory driven by a generalized Langevin equation (GLE) modifies the future statistics of the random process. We will experimentally demonstrate the interplay between the history of the particle and the conditional colored thermal force.

\section{Multiple Conditioning on velocity}
\label{section2}
The fluctuation dissipation theorem, formalized by Kubo \cite{kubo_fluctuation-dissipation_1966}, connects the frictional kernel of a stochastic system to the generator of fluctuations. For a stochastic observable $x$, we can model the dynamics with a GLE of the form
\begin{equation}
    \label{generic_GLE}
    m \ddot{x}(t) = -\int_{-\infty}^th(t-\tau)\dot{x}(\tau)d\tau +R(t) ,
\end{equation}
where $h(t)$ is the memory kernel specific to each system. The fluctuation-dissipation theorem then consists of two equations, which we will hereafter refer to as the fluctuation-dissipation theorem of the first and second kind. These equations take the form respectively 
\begin{align}
    C_{vv}(t) &= k_B T\mu(t), \\
    \langle R(t)R&(t+t')\rangle = k_B T h(|t'|),
\end{align}
where $\mu(t)$ is the admittance of the system and $C_{vv}(t)$ is the velocity autocorrelation function (VACF). The above relations can be derived via Fourier techniques by enforcing the equipartition theorem and stationarity \cite{kubo_fluctuation-dissipation_1966}. However, there is another representation, termed the ``initial-value representation" \cite{giona_dynamic_2025}, that models dynamics without considering the infinite past of the system. This initial-value representation of the GLE (IVRGLE) takes the form
\begin{equation}
        m \ddot{x}(t) = -\int_{0}^th(t-\tau)\dot{x}(\tau)d\tau +R_{eff}(t) .
\end{equation}
The IVRGLE has been studied extensively \cite{wang_linear_1996, lutz_fractional_2001, mainardi_fractional_2008, burov_fractional_2008, sandev_langevin_2014,bakalis_hydrodynamic_2023, quevedo_emergent_2024, camargo_solution_2009}. Note that formally $R(t) \ne R_{eff}(t)$; rather, as argued by Kubo
\begin{equation}
    \label{R_vs_Reff}
    R_{eff}(t) = R(t) - \int_{-\infty}^0h(t-\tau)\dot{x}(\tau)d\tau .
\end{equation}
Again, in his seminal work, Kubo argues that despite the formal inequality, the fluctuation-dissipation theorems of the first and second kind still hold for the IVRGLE. \par
The derivation presented in \cite{kubo_fluctuation-dissipation_1966} relies on the assumptions that $\langle R_{eff}(t)\rangle  = 0$, $\langle R_{eff}(t)v_0\rangle = 0$. We will refer to the second of these as the Langevin condition. As evident in Eq. \ref{R_vs_Reff}, the statistical equivalence of the thermal force in the two representations is a consequence of the interplay between the thermal force, initial conditions, and history of the particle. Indeed, to enforce the Langevin condition, we require
\begin{equation}
    \langle R(t)v_0\rangle = \int_{-\infty}^{0}h(t-\tau)C_{vv}(\tau)d\tau .
\end{equation}
\begin{figure}
    \includegraphics{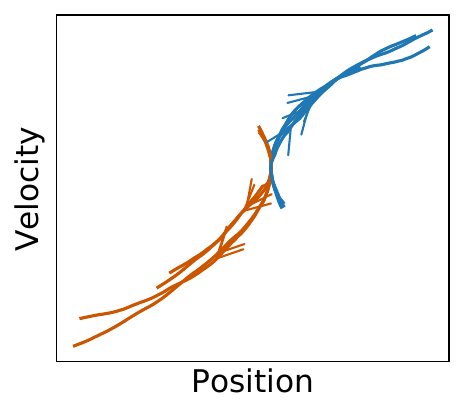}
    \caption{Example non-Markovian trajectories moving through phase space. Arrows denote direction of time. Despite all trajectories meeting at the same point in phase space, the future paths differ statistically due to their differential past.}
    \label{dir_graph_fig}
\end{figure}

This cross correlation is accessible directly from the GLE \cite{london_forcevelocity_1977}, and, as argued in \cite{boynewicz_observation_2026}, is the key relation to derive the IVRGLE directly from the GLE. Thus, the cross correlation, which we term the thermal-velocity function, plays a key role in the Langevin framework. \par
Recent results demonstrate that the equivalence of the two descriptions is a consequence of the fact that one cannot learn about the state of hidden degrees of freedom with a single measurement \cite{murugaExtractionWorkHidden2026}. Conversely, the authors show, when we condition at multiple moments, we can directly infer some information about the state of hidden degrees of freedom. This fact is not surprising, as the non-Marokivan nature of the system breaks time locality. Thus, by learning more information about the past, one would expect better predictions for the future.\par We provide a visualization of this effect in Fig. \ref{dir_graph_fig} where we plot several different stochastic trajectories governed by a GLE with an exponential memory kernel. The simulations are described in detail in Appendix \ref{exp_mode_analysis}. Despite all of the trajectories meeting at the same point in phase space, the different histories yield different statistical futures for the particles. We again emphasize this discrepancy is a consequence of coarse graining; while in the phase space of the particle all the trajectories meet, in the extended phase space that includes the relevant hidden degrees of freedom, the trajectories never converge. Clearly, for such scenarios, the equivalence of $R(t)$ and $R_{eff}(t)$ must break. \par

To describe Brownian trajectories conditioned at multiple moments in the past, we must derive the probability distributions for both the thermal force and the history kernel. To do so, we assume that the thermal force is a Gaussian stochastic process. While alternative descriptions involving counting processes exist \cite{pezzottiFluidparticleInteractionsFluctuationdissipation2024}, the Gaussian assumption has proven sufficient for accessible timescales in dense fluids with simple and complex rheologies. Furthermore, the structure of Gaussian random variables will provide the analytic tractability necessary to make progress. \par
In the GLE, both the history and the thermal force are modified from their equilibrium values when conditioned out of equilibrium. We can analyze these conditional effects explicitly by dividing the memory kernel at $t=0$. Then the GLE takes the form
\begin{widetext}
\begin{equation}
    m\ddot{x} = -\int_0^th(t-\tau)v(\tau)d\tau -\int_{-\infty}^0h(t-\tau)v(\tau)d\tau +R(t) .
\end{equation}
For compactness, we define
\begin{equation}
    H(t) = -\int_{-\infty}^0 h(t-\tau)v(\tau)d\tau .
\end{equation}
Suppose we condition our trajectory at two moments in time separated by $t^\star$. Then without loss of generality, define the later time to occur at $t=0$. Under the assumption that $R(t)$ is Gaussian, we can calculate the mean trajectory and the magnitude of the fluctuations around this mean. Assuming we have measured the velocity at v(0) and $v(-t^\star)$, it follows that 
\begin{align}
    \langle H(t) | v(0), v(-t^\star)\rangle &= \begin{pmatrix}
\langle H(t)v(0) \rangle&  \langle H(t)v(-t^\star) \rangle
\end{pmatrix}
\begin{pmatrix}
    C_{vv}(0) & C_{vv}(t^\star) \\
    C_{vv}(t^\star) &C_{vv}(0)
\end{pmatrix}^{-1}
\begin{pmatrix}
v(0) \\ v(-t^\star)
\end{pmatrix}\\
\langle R(t) | v(0), v(-t^\star)\rangle &= \begin{pmatrix}
\langle R(t)v(0) \rangle&  \langle R(t)v(-t^\star) \rangle
\end{pmatrix}
\begin{pmatrix}
    C_{vv}(0) & C_{vv}(t^\star) \\
    C_{vv}(t^\star) &C_{vv}(0)
\end{pmatrix}^{-1}
\begin{pmatrix}
v(0) \\ v(-t^\star)
\end{pmatrix}.
\end{align}
Utilizing the thermal-velocity function allows direct evaluation of the two expressions. Simplifying the linear algebra yields

\begin{multline}
    \langle R(t) + H(t) | v(0), v(-t^\star)\rangle =\frac{v(-t^\star) C_{vv}(0) - v(0)C_{vv}(t^\star)}{C_{vv}^2(0) - C^2_{vv},{(t^\star)}} \\ \times \left(\int_{-\infty}^{-t^\star}h(t - \tau) C_{vv}(|\tau + t^{\star}|)d\tau-\int_{-\infty}^{0}h(t - \tau) C_{vv}(|\tau + t^{\star}|)d\tau \right).
\end{multline}

Thus, unlike in the case where we condition on only one velocity where $\langle R(t)+H(t)|v_0\rangle = 0$, we see that conditioning on multiple velocities leads to an imbalance on the mean value of the thermal force and history force acting on the particle. Because the two terms involve identical integrands, we can combine the two effects into a single term of the form 
\begin{align}
\langle R(t) + H(t)| v(0), v(-t^\star)\rangle &= -\frac{v(-t^\star) C_{vv}(0) - v(0)C_{vv}(t^\star)}{C_{vv}^2(0) - C^2_{vv}{(t^\star)}}\Phi(t, -t^\star), \\
\Phi(t, -t^\star) &= \int_{-t^\star}^0 h(t - \tau) C_{vv}(|\tau + t^{\star}|)d\tau .
\end{align}

 We therefore expect to find some mean trajectory for the particle given specific values for $v(0), v(-t^\star)$. In this case, the resulting mean trajectory is given by the convolution of the forcing and the Green's function of the relevant GLE, $B(t)$, along with a term accounting for the initial velocity of the particle such that
\begin{equation}
    \langle x(t) | v(0), v(-t^\star)\rangle = mB(t)v(0) + \int_0^t B(t-t')\langle R(t') + H(t')| v(0), v(-t^\star)\rangle dt' .
\end{equation}
We demonstrate such trajectories for a Brownian particle in a Newtonian fluid in the following section. Furthermore, the conditional trajectory only depends on events occurring between $0$ and $-t^\star$. Thus, we still need not consider events arbitrarily distant in the past.\par
Just as such multiple conditioning impacts the first moment of the particle's motion, it also affects the fluctuations around the mean trajectory. Intuitively, this makes sense as learning more about the past history of the particle allows us to infer more about the surrounding bath and therefore make stronger predictions for the future trajectory of the particle. A more detailed description of the calculation is provided in Appendix \ref{calculations}. Assuming we condition on a previous set of velocities $v(0), v(t_1'), ... v(t_N')$, the resulting expression for the fluctuations becomes
\begin{equation}
    \sigma[R_{eff}(t_1) R_{eff}(t_2)|v(0),v(t_1),...,v(t_N)] = \langle R(t_1)R(t_2)\rangle  - \sum_{i=0}^N \sum_{j=0}^N\mathcal{V}^{-1}_{ij} \Phi(t_1, t_i')\Phi(t_2, t_j') ,
\end{equation}
where we define $R_{eff}(t) = R(t)+H(t)$ in line with the previous discussion, although note here as a consequence of the multiple conditioning $R_{eff}(t)$ and $R(t)$ do not have the same statistical properties, $\sigma$ is the standard deviation around the mean value of its argument, and $\mathcal{V}_{ij}^{-1}$ represents the $ij^{th}$ component of the inverse of the velocity covariance matrix between $v(0), v(t_1), ...,v(t_N)$. Again, this conditional variance leads to a conditional effect on the trajectory of the Brownian particle via convolution with the Green's function of the system. The properties of $R_{eff}(t)$ define the initial state of the hidden degrees of freedom in our course-grained description. In other language, $R_{eff}(t)$ defines the ``preparation class'' of the microscopic system \cite{grabertMicrodynamicsTimeevolutionMacroscopic1977}. Again, we note the compact form of the expression as a consequence of the thermal-velocity function.
\end{widetext}
To make contact with the broader stochastic dynamics literature, we can frame these conditional quantities with the language of information theory. In particular, as in \cite{murugaExtractionWorkHidden2026, leightonDecomposingNonMarkovianHistory2025}, we can calculate the mutual information between the future thermal force and the past velocity trajectory of the particle. For sets of Gaussian random variables $A$ and $\{B_1, B_2, B_3,...\}$, the mutual information \cite{noauthor_entropy_2005} can be written as
\begin{equation}
     \mathcal{I}\left[ A;\{B_1, B_2,...\}\right] = \frac{1}{2}\log_2\left[\frac{\sigma^2[A]}{\sigma^2[A|\{B_1, B_2,...\}]}\right].
\end{equation}
Thus, for the thermal force conditioned on some set of velocities, we find

\begin{multline}
    \mathcal{I}\left[R_{eff}(t); \{v(t_0), v(t_1), ...v(t_n)\}\right] = \\\frac{1}{2}\log_2\left[\frac{\langle R^2(t)\rangle}{\sigma^2[R_{eff}(t)|\{v(0),v(t_1),...,v(t_n)\}]} \right] .
\end{multline}

We note the similar form of these expressions to \cite{leightonTractableModelTunable2025}, where the authors perform similar calculations for non-Markovian processes not governed by a GLE. \par

\begin{figure}
    \includegraphics[scale=0.9]{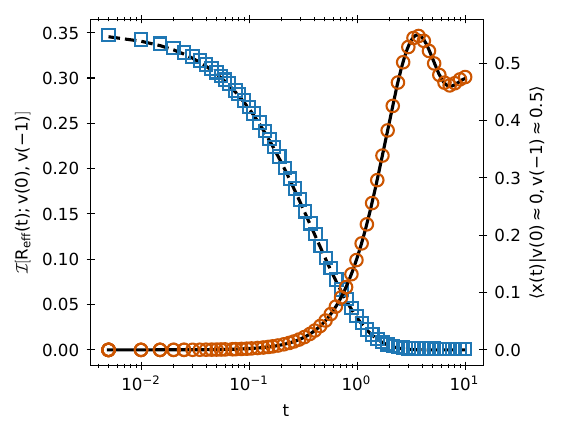}
    \caption{Statistics for a particle in a bath governed by a single exponential mode when conditioned on $v(0)$ and $v(-t^\star)$. Mean trajectory (solid line) assuming $v(0)\approx0$, $v(-1) \approx-0.5$ and mutual information (dashed line) conditioned on $v(0)$ and $v(-1)$. The circles and squares correspond to results from a simulation of the GLE for the mean and mutual information respectively.}
    \label{exponential_fig}
\end{figure}

As an example, we consider the case in which our memory kernel consists of a single exponential mode such that $h(t) = A e^{-t/\mathcal{T}}$. The simple form allows us to write down analytic results. The details of the calculations can be found in Appendix \ref{exp_mode_analysis}. We plot the resulting curves in Fig. \ref{exponential_fig}. For simplicity, we take $A = \mathcal{T} = m = k_B T = 1$. We see that, when we condition on multiple velocities, we recover a nontrivial initial state for the surrounding bath. The conditioned bath forces the particle in a set direction until thermalization. We also see at short times the mutual information is large as we can predict the state of the bath well. As $\tau$ increases, we can infer less about the initial state of the bath and the mutual information decays to $0$. To verify these analytic predictions, we simulate the relevant GLE and extract the mean trajectory and mutual information from the simulated stochastic trajectories. The simulation generates a realization of $R(t)$ with the correct statistical properties set by fluctuation dissipation and then tracks the history kernel value directly. We find the simulation agrees well with the theoretical predictions for the multiple conditioning. See Appendix \ref{exp_mode_analysis} for details on the simulation.

\section{Hydrodynamic Brownian motion and Experimental Results}
\label{section3}
The stochastic motion for a particle trapped in an optical tweezer and immersed in a dense fluid is described by the hydrodynamic generalized Langevin equation (hGLE). For a spherical particle in an incompressible fluid with no-slip boundary conditions, the hGLE takes the form
\begin{align}
    \label{hGLE}
    &M\ddot{x} = -\gamma \dot{x} -\gamma \sqrt{\frac{\tau_f}{\pi}}\int_{-\infty}^t\frac{\ddot{x}(t')}{\sqrt{t-t'}}dt'+R^h(t) - K x, \\
    &\tau_f = \frac{\rho_f a^2}{\eta} ,\\
    &M = m + \frac{2}{3}\pi a^3\rho_f ,
\end{align}
where $\gamma = 6 \pi a \eta$, $K$ is the trap strength, $\eta$ is the fluid's viscosity, $\rho_f$ is the density of the fluid, $R^h$ is the hydrodynamic thermal force, and $a$ is the particle's radius \cite{vladimirsky_hydrodynamical_1945, hinch_application_1975}. Note, unlike in the previous section, it is the acceleration instead of the velocity that appears in the memory kernel. This feature of the memory kernel has been extensively explored in recent theoretical works \cite{procopio_modal_2023, boynewicz_brownian_2026}. The memory kernel is due to momentum exchange between the particle and surrounding fluid, and is called the Basset force \cite{basset_treatise_1888}. Consequences of the Basset force include the algebraic decay of the VACF \cite{alder_velocity_1967, alder_decay_1970, zwanzig_hydrodynamic_1970}, a modified transition from diffusive to ballistic regimes \cite{huang_direct_2011}, and a unique fractal dimension of velocity time series \cite{thumann_fractal_2026}. As a consequence of the appearance of the acceleration, an additional boundary term is required in the initial-value representation of the dynamics such that
\begin{multline}
        M\ddot{x} = -\gamma \dot{x} -\gamma \sqrt{\frac{\tau_f}{\pi}}\int_{0}^t\frac{\ddot{x}(t')}{\sqrt{t-t'}}dt' \\-  \gamma \sqrt{\frac{\tau_f}{\pi}}\frac{v_0}{\sqrt{t}}+R^h_{eff}(t) - Kx .
\end{multline}
This result can be derived from the full-history representation \cite{boynewicz_observation_2026}, by carefully considering initial conditions for the Laplace transform of the kernel \cite{procopio_modal_2023}, or by integration-by-parts of a more singular memory kernel acting on the velocity of the particle \cite{lutz_fractional_2001}.
Note again $R^h_{eff}(t)$ is an effective thermal force with the same autocorrelation function as $R^h(t)$ in Eq. \ref{hGLE} and satisfying the Langevin condition $\langle R^h_{eff}(t)v_0\rangle =0$. The above equation correctly predicts future statistical quantities assuming we know the initial position and velocity of the particle. Again, due to the appearance of acceleration instead of velocity in the memory kernel, the thermal-velocity cross correlation takes the slightly different form of

\begin{equation}
    \langle R^h(t)v(0)\rangle = -\gamma \sqrt{\frac{\tau_f}{\pi}}\int_{-\infty}^0\frac{C_{vv}(t')}{2(t-t')^{3/2}}dt' .
\end{equation}
Despite these subtleties, the hydrodynamic GLE offers a great opportunity to test the conditional Brownian motion theory developed in the previous section for several reasons. Importantly, the kernel is derived directly from linearized incompressible hydrodynamics. Thus, unlike in many viscoelastic systems where the kernel is dependent on phenomenological parameters, we have a rigorous connection to hydrodynamics depending only on well-characterized properties of the fluid ($\rho_f$, $\eta$) and the specific particle-trap system ($a$, $K$, $\rho$). Such fluid-inertial kernels are universal; any system in which the density of the particle and the bath are comparable should have an analogous term. The validity of the theory has been well tested experimentally. Finally, the singular nature of the memory kernel implies the short time forcings are dominated by the fluid-inertial coupling instead of the impulsive viscous damping. \par
To test the multiple conditioning theory on a physical system, we use data collected for a barium-titanate microsphere optically trapped with counter-propagating laser beams in acetone. The experiment, calibrations, and data analysis are described in \cite{boynewicz_observation_2026}. A fit on the sphere found a radius of $3.4 \pm 0.1 \mu m$ and a trap strength of $78 \pm 4 \mu N/m$. 
We note that conditioning on just the initial position and velocity is considered for the same hydrodynamic setup in \cite{boynewicz_observation_2026}. The resulting mean trajectory after conditioning is shown to be 
\begin{multline}
   \langle x(t)|v(0), x(0)\rangle = Mv(0) B(t) +x(0)(MA(t) \\ - \gamma B(t) + \gamma \sqrt{\tau_f} D(t)) ,
\end{multline}

\begin{figure*}
    \includegraphics{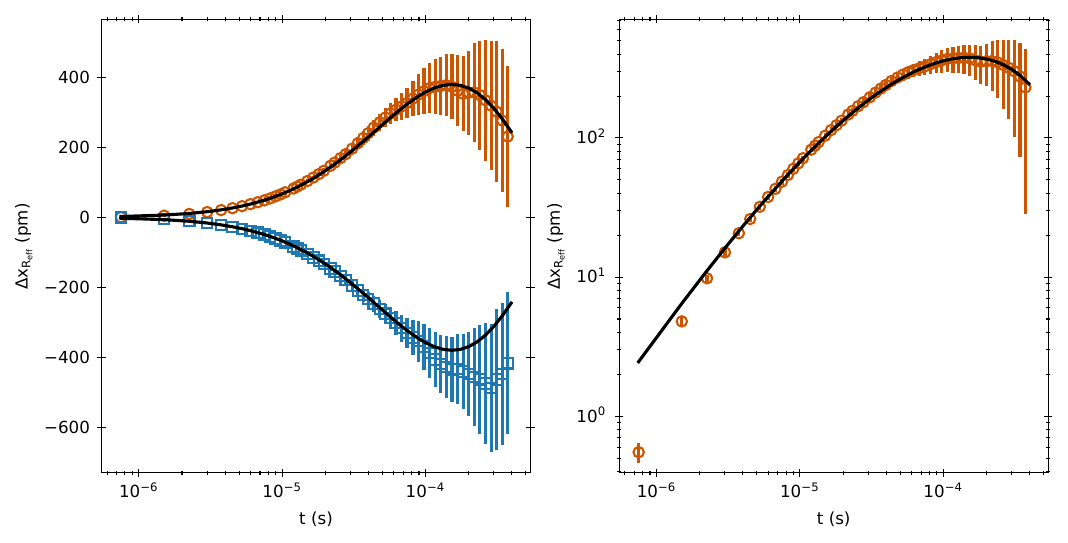}
    \caption{Mean trajectory when conditioning the hydrodynamic Brownian motion at two times. Left: the black lines are theoretical curves. The circles correspond to experimental trajectories with a velocity close to $0$ at $t=0$ and a positive velocity at $t=-6\mu s$. The squares correspond to experimental trajectories with a velocity close to $0$ at $t=0$ and a negative velocity at $t=-6\mu s$. Right: mean trajectory with a log scale. The orange circles correspond to a velocity at $t=0$ close to $0$ and positive at $t=-6\mu s$.}
    \label{mean_normal}
\end{figure*}

where A, B, and D are formally defined in Appendix \ref{hydro_theory}.
As a first demonstration of multiple conditioning, we consider the mean trajectory of the trapped microsphere when conditioned on $v(0) = 0$ and $v(-t^\star)$. Limited statistics prevent extraction of the mean trajectory for a specific value of $v(-t^\star)$. There are two main reasons for this limitation. First, by conditioning on a second velocity, we significantly reduce the number of accessible trajectories over the case of conditioning on a single velocity as in \cite{boynewicz_observation_2026}. Second, the expected magnitude of these trajectories is smaller since the motion is driven by just the non-equilibrium state of the surrounding fluid. Thus, we require more trajectories to average out the fluctuations. \par
To move beyond this restriction, we condition just the sign of $v(-t^\star)$. This allows us to access a greater number of relevant sub-samples from our equilibrium trajectory while still conditioning the surrounding fluid in a nontrivial way. In the case $v(0) = 0$, $v(-t^\star) > 0$, we can calculate the mean trajectory via a calculation of $\langle v(-t^\star)|v(0)=0, v(-t^\star) > 0\rangle$. By restricting our attention to half of the real line, it follows that
\begin{equation}
    \langle v(-t^\star)|v(0)=0, v(-t^\star) > 0\rangle =\sqrt{\frac{2}{\pi} \langle v^2(t^\star)|v(0)=0\rangle } .
\end{equation}
With access to this mean velocity, we can apply the machinery of the previous section to obtain
\begin{multline}
    \label{hydro_mean_traj}
    \langle x(t)|v(0) = 0,v(-t^\star) > 0\rangle =  \sqrt{\frac{2}{\pi}\langle v^2(t^\star)|v(0)=0\rangle}\\ \times \int_0^t dt' B(t-t') \frac{ C_{vv}(0)}{C_{vv}^2(0) - C^2_{vv}{(t^\star)}} \Phi^h(t', -t^\star),
\end{multline}
\begin{equation}
        \Phi^h(t', -t^\star) = \gamma \sqrt{\frac{\tau_f}{\pi}} \int_{-t^\star}^0 \frac{ C_{vv}(|\tau + t^{\star}|)}{2(t'-\tau)^{3/2}}d\tau .
\end{equation}

Indeed, when such trajectories are isolated from experimental data, we do see mean trajectories. Experimental results along with numerical approximations of Eq. \ref{hydro_mean_traj} can be seen in Fig. \ref{mean_normal}. We extract experimental trajectories with velocities close to $0$ by conditioning $v(0) < 0.1\Delta v$. The relevant experimental data source consists of $6$ time series for the Brownian particle with a small physical time separation between each series set by the experimental digitizer's electronics. Thus, to extract the conditional curve, we gather all relevant trajectories within each of the six time series and average them together. Since $\langle v(-t^\star)x(0)\rangle$ is nonzero, we also track the average starting position and subtract off the average trajectory predicted by this average position. The six average trajectories from the six time series are taken as independent measurements of the conditional trajectory. The variance between these six trajectories is used to set the uncertainties shown in Fig \ref{mean_normal}. To ensure statistical independence between the trajectories and to limit edge effects, we discard the first and last $5000$ points of each time series. \par
In the case that $v(-t^\star) <0$, we expect the same trajectory but with opposite sign, which is also confirmed in Fig. \ref{mean_normal}. While limited statistics still make it difficult to draw strong conclusions at long times, we see that the double conditioning does indeed provide access to nontrivial states of the fluid. Note in Fig. \ref{mean_normal} that the experimental data deviates significantly for the first data point at $0.75 \mu s$ and the data slightly lags the theoretical curve for the next couple of points. We attribute this to a necessary artifact of the conditioning process. Since the velocity time series is calculated via a finite differencing scheme, when we condition on $v(0)$, there is also an implicit conditioning on the next data point $x(0.75 \mu s)$. Improved time resolution or an independent measurement of the particle's velocity directly could limit this discrepancy. \par
\begin{figure}
    \includegraphics{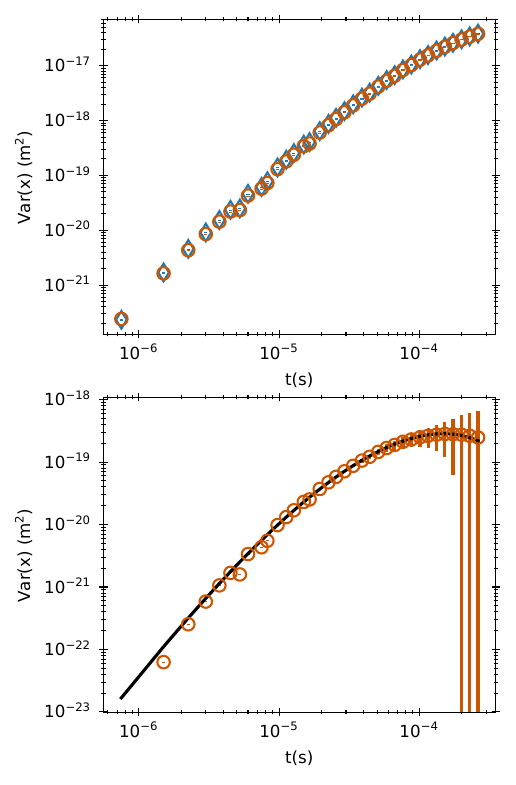}
    \caption{Difference in fluctuations around the mean trajectory between conditioning on just initial velocity and  when conditioned at three separate moments: $v(0)$, $v(-3\mu s)$, and $v(-6 \mu s)$. In the top panel, we plot the fluctuations when conditioned on just the initial velocity (diamonds) and when conditioned on the three velocities (circles). In the bottom panel, we plot the difference between the two fluctational curves. Circles are from experimental results and the solid black line is from theory. Error bars calculated using the blocking method \cite{flyvbjerg_error_1989}.}
    \label{three}
\end{figure}
\begin{figure}
    \includegraphics{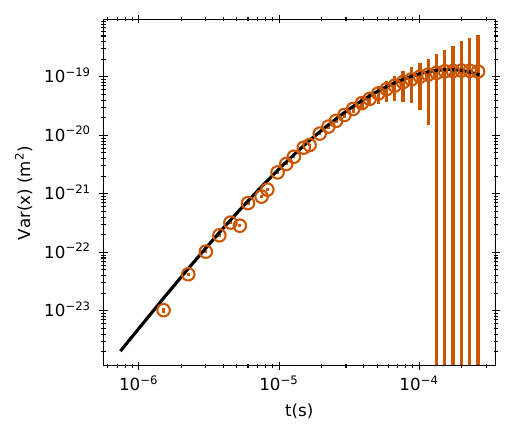}
    \caption{Difference in the fluctuations around the mean trajectory when conditioned on $2$ versus $4$ velocities. For the $2$ velocity case, we condition on $v(0)$ and $v(-3 \mu s)$. For the $4$ velocity case, we condition on $v(0)$, $v(-3\mu s)$, $v(-6 \mu s)$, and $v(-9 \mu s)$. Circles are results from experimental times series and the solid black line is from theory. Error bars calculated with the blocking method \cite{flyvbjerg_error_1989}.}
    \label{two_four}
\end{figure}

Again, limited statistics make it intractable to isolate mean trajectories when conditioned on three or more velocities. However, note that the form for the fluctuations around the mean trajectory depends only on the number and time at which the trajectory is conditioned. Thus, by finding the fluctuations around the mean trajectory for every point in the experimental data set, we can maintain significant statistics and condition on more than two velocities. To do so, we perform the following procedure for every point in the data set with sufficient subsequent points to define a future trajectory. First, define a point as $t=0$. Then, consider the subsequent points as the future trajectory. Grab the previous velocities $v(-t_1), v(-t_2),...v(-t_n)$. Using these previous velocities and the initial conditions of the microsphere at $t=0$ (i.e. $x(0), v(0)$), calculate the theoretical future mean trajectory. Subtract this mean trajectory from the observed trajectory, and square the result to get the fluctuations. Repeat this procedure for every relevant data point in the experimental data set. As a consequence of the hydrodynamic theory, the predicted trajectory, $x_p$, we subtract off is
\begin{multline}
    x_p[t, v(0), v(-t_1),...,v(-t_n),x(0)] = Mv(0) B(t) \\ +x(0)(MA(t) - \gamma B(t) + \gamma \sqrt{\tau_f} D(t))+\chi(t) ,
\end{multline}
\begin{equation}
    \label{hydro_chi_def}
    \chi(t) = \sum_{i=0}^n\sum_{j=0}^n\mathcal{V}_{ij}^{-1} v(-t_i) \Phi^h(t, -t_j) .
\end{equation}
Note that it is necessary to subtract off the motion due to the initial position because while $\langle x(t)v(t)\rangle = 0$, $\langle x(t+t^\star)v(t)\rangle \neq 0$ when the particle is in a harmonic trap. Thus, the initial position should vary based on the prior conditioned velocities. To isolate just the effects of the conditioned bath, we subtract off any mean trajectory attributable to the initial position. Note in principle incorporating knowledge of the position across time into our inference of $R_{eff}$ could also yield stronger predictions, but for simplicity we only incorporate our velocity knowledge when considering the state of the bath. We also note this procedure is slightly different than that presented in \cite{boynewicz_observation_2026}, where the mean trajectory was determined empirically by averaging all trajectories in the time series with similar initial velocities. The advantage of this empirical method is the subtraction of any correlated electronic or optical noise sources in the system that lie below equilibrium correlation functions. Indeed, there appears to be such a correlated noise source around $10 \mu s$ in Fig. \ref{three} and \ref{two_four}. The empirical method also minimizes the effects of any uncertainties in the calibrated parameters of the system. However, we cannot apply the empirical method when conducting the multiple conditioning approach as easily since, again, this would require too long a time trace to accurately model. Thus, for simplicity, we apply the procedure outlined above in which the theoretical mean trajectory is subtracted off. Also note, as in \cite{boynewicz_observation_2026}, our velocity standard deviation is $98\%$ that of the predicted Maxwell-Boltzmann prediction. Thus, we scale $v(t_i)$ accordingly in Eq. \ref{hydro_chi_def}. \par
Finally, we note that the difference between these conditional fluctuations and those generated by the equilibrium thermal force are small; thus, to isolate the conditional effect, we also calculate the fluctuations around the mean trajectory assuming only knowledge of $v(0), x(0)$. In practice, this is accomplished in an identical procedure to the multiple conditioning case but with $\chi(t)$ set to $0$. The results of this procedure can be seen in Fig. \ref{three}. We plot the difference between conditioning solely on the initial velocity and conditioning on $ v(0), v(-3\mu s), v(-6 \mu s)$. 

Additionally, in Fig. \ref{two_four}, we plot the difference in the fluctuations between conditioning on $v(0), v(-3\mu s)$ and $v(0), v(-3\mu s), v(-6 \mu s), v(-9 \mu s)$. The results are clear: by conditioning on more than one velocity, we can model the fluid environment more effectively and predict the future velocity of the particle with reduced fluctuations. It is also clear that we expect diminishing returns; the difference between conditioning on 4 vs 2 velocities is less than the difference on conditioning between 1 and 3. Our inability to reduce the fluctuations indefinitely is a sign of our inability to access the truly microscopic fluctuations. 

\section{Conclusions}
\label{conclusion}
We have developed, through theoretical analysis, experimental observation, and numerical simulation, the dynamics of a GLE system when conditioned at multiple past moments. By conditioning at multiple times, we validate the work in \cite{murugaExtractionWorkHidden2026}, demonstrating the ability to access nontrivial bath states. The key to this development is the thermal-velocity function. The value in this work rests in the widespread use of GLEs for studying many physical systems, spanning both spatial and temporal scales. At the same time, the results should not be overstated. Experimental investigations of the consequence of multiple conditioning exist \cite{murugaExtractionWorkHidden2026}. Furthermore, due to the Gaussian nature of the governing thermal force, access to the second moments is necessarily sufficient to construct all such conditional correlations. Since such second moments have been previously observed experimentally, these result were implicitly demonstrated in these prior experiments. In this work, we simply apply well-known results of Gaussian random variable theory to GLEs to obtain the relevant analytic expressions. It is the structure of fluctuation-dissipation that yields nice results for these calculations.\par
The equivalence of $R(t)$ and $R_{eff}(t)$ between the GLE and IVRGLE is shown to be a consequence of our ignorance of the past. The two are only equivalent if we have no knowledge beyond the initial conditions of the particle. With greater certainty of the particle's past, we can make more accurate predictions for the particle's future. This is unsurprising as the GLE lacks time locality. This ability, despite the qualifications raised on its novelty in the previous paragraph, opens the door to stronger control protocols in these thermal systems. The results can be generalized to include non-autonomous forces to optimize driving protocols similar to those found in \cite{murugaExtractionWorkHidden2026}. The non-Markovian nature of the equation demands dependence on all previous moments in time. By quantification of this dependence through the thermal-velocity function, we hope to aide investigations utilizing such GLEs across the physical sciences. These quantitative results could also prove useful for tests of stochastic thermodynamics with autonomous forcings \cite{jarzynskiFluctuationTheoremsAutonomous2025} where the transfer of energy and entropy between a particle and surrounding bath is key.
\par
In several of our recent works \cite{boynewicz_observation_2026, thumann_fractal_2026, boynewicz_brownian_2026}, we have shown how a sub-sampling of an equilibrium trajectory can allow experimental observation of non-equilibrium thermalization processes. Despite these results, the inability to prepare the surrounding bath limited the sorts of non-equilibrium states one could access. The multiple conditioning formalism presented in this work demonstrates a route to access conditioned bath states. As evident from Section \ref{section3}, the statistics necessary to observe such behavior are large and there is still a strong coupling between the initial conditions of the particle and the states of the bath that we can easily access. Nevertheless, this is an at least in principle route to expand the efficacy of this sub-sampling technique towards broader non-equilibrium initial states. By a suitable sub-sampling, it is in principle possible to watch a system and surrounding bath thermalize from non-equilibrium states with access to sufficient equilibrium trajectories.
\begin{acknowledgments}
    J.B. is supported by the NSF Graduate Research Fellowship Program under grant no. DGE 2137420. M.C.T. is supported by the NDSEG Fellowship under the Air Force Office of Scientific Research award number FA9550-23-F-0014 in the amount of \$136,200. This research is supported by the Sid W. Richardson Foundation. We thank Massimiliano Giona and Giuseppe Procopio for productive conversations.
\end{acknowledgments}

\section*{Data Availability}
The data used in this study are available at Ref. \cite{DryadDataObservation}.

\bibliography{references}

@article{alder_decay_1970,
  title = {Decay of the {{Velocity Autocorrelation Function}}},
  author = {Alder, B. J. and Wainwright, T. E.},
  year = 1970,
  month = jan,
  journal = {Physical Review A},
  volume = {1},
  number = {1},
  pages = {18--21},
  issn = {0556-2791},
  doi = {10.1103/PhysRevA.1.18},
  urldate = {2025-06-24},
  copyright = {http://link.aps.org/licenses/aps-default-license},
  langid = {english}
}

@article{alder_velocity_1967,
  title = {Velocity {{Autocorrelations}} for {{Hard Spheres}}},
  author = {Alder, B. J. and Wainwright, T. E.},
  year = 1967,
  month = jun,
  journal = {Physical Review Letters},
  volume = {18},
  number = {23},
  pages = {988--990},
  issn = {0031-9007},
  doi = {10.1103/PhysRevLett.18.988},
  urldate = {2025-06-24},
  copyright = {http://link.aps.org/licenses/aps-default-license},
  langid = {english}
}

@article{ashkin_observation_1986,
  title = {Observation of a Single-Beam Gradient Force Optical Trap for Dielectric Particles},
  author = {Ashkin, A. and Dziedzic, J. M. and Bjorkholm, J. E. and Chu, Steven},
  year = 1986,
  month = may,
  journal = {Optics Letters},
  volume = {11},
  number = {5},
  pages = {288--290},
  publisher = {Optica Publishing Group},
  issn = {1539-4794},
  doi = {10.1364/OL.11.000288},
  urldate = {2025-07-28},
  copyright = {\copyright{} 1986 Optical Society of America},
  langid = {english}
}

@article{bakalis_hydrodynamic_2023,
  title = {Hydrodynamic Fluctuations in the Presence of One Parameter {{Mittag-Leffler}} Friction},
  author = {Bakalis, Evangelos and Zerbetto, Francesco},
  year = 2023,
  month = jun,
  journal = {Physica A: Statistical Mechanics and its Applications},
  volume = {620},
  pages = {128780},
  issn = {03784371},
  doi = {10.1016/j.physa.2023.128780},
  urldate = {2025-06-24},
  langid = {english}
}

@article{baldovinOptimalControlLevitated2025a,
  title = {Optimal {{Control}} of {{Levitated Nanoparticles}} through {{Finite-Stiffness Confinement}}},
  author = {Baldovin, Marco},
  year = 2025,
  journal = {Physical Review Letters},
  volume = {135},
  number = {9},
  doi = {10.1103/pss4-b69w}
}

@book{basset_treatise_1888,
  title = {A {{Treatise}} on {{Hydrodynamics}}: {{With Numerous Examples}}},
  shorttitle = {A {{Treatise}} on {{Hydrodynamics}}},
  author = {Basset, Alfred Barnard},
  year = 1888,
  publisher = {{Deighton, Bell and Company}},
  googlebooks = {5u9JAAAAMAAJ},
  langid = {english}
}

@misc{boynewicz_brownian_2026,
  title = {Brownian Motion: Non-Equilibrium States from Equilibrium Trajectories -- Recovering Hydrodynamic Regimes from Prepared Displacement Measurements},
  shorttitle = {Brownian Motion},
  author = {Boynewicz, Jason and Thumann, Michael C. and Procopio, Giuseppe and Giona, Massimiliano},
  year = 2026,
  month = may,
  number = {arXiv:2605.16247},
  eprint = {2605.16247},
  primaryclass = {cond-mat.stat-mech},
  publisher = {arXiv},
  doi = {10.48550/arXiv.2605.16247},
  urldate = {2026-05-18},
  archiveprefix = {arXiv}
}

@misc{boynewicz_observation_2026,
  title = {Observation of Super-Ballistic {{Brownian}} Dynamics in Liquid},
  author = {Boynewicz, Jason and Thumann, Michael C. and Raizen, Mark G.},
  year = 2026,
  month = jan,
  pages = {53345541 bytes},
  publisher = {Dryad},
  doi = {10.5061/DRYAD.PVMCVDNZ4},
  urldate = {2026-05-06},
  collaborator = {{of Texas at Austin}, The University},
  copyright = {Creative Commons Zero v1.0 Universal},
  langid = {english}
}

@article{burov_fractional_2008,
  title = {Fractional {{Langevin}} Equation: {{Overdamped}}, Underdamped, and Critical Behaviors},
  shorttitle = {Fractional {{Langevin}} Equation},
  author = {Burov, S. and Barkai, E.},
  year = 2008,
  month = sep,
  journal = {Physical Review E},
  volume = {78},
  number = {3},
  pages = {031112},
  publisher = {American Physical Society},
  doi = {10.1103/PhysRevE.78.031112},
  urldate = {2025-05-14}
}

@article{camargo_solution_2009,
  title = {Solution of the Fractional {{Langevin}} Equation and the {{Mittag}}--{{Leffler}} Functions},
  author = {Camargo, R. Figueiredo and Chiacchio, Ary O. and Charnet, R. and {Capelas de Oliveira}, E.},
  year = 2009,
  month = jun,
  journal = {Journal of Mathematical Physics},
  volume = {50},
  number = {6},
  pages = {063507},
  issn = {0022-2488},
  doi = {10.1063/1.3152608},
  urldate = {2025-06-09}
}

@article{clercx_brownian_1992,
  title = {Brownian Particles in Shear Flow and Harmonic Potentials: {{A}} Study of Long-Time Tails},
  shorttitle = {Brownian Particles in Shear Flow and Harmonic Potentials},
  author = {Clercx, H. J. H. and Schram, P. P. J. M.},
  year = 1992,
  month = aug,
  journal = {Physical Review A},
  volume = {46},
  number = {4},
  pages = {1942--1950},
  issn = {1050-2947, 1094-1622},
  doi = {10.1103/PhysRevA.46.1942},
  urldate = {2025-05-14},
  copyright = {http://link.aps.org/licenses/aps-default-license},
  langid = {english}
}

@article{cui_optimal_2008,
  title = {Optimal Decoherence Control in Non-{{Markovian}} Open Dissipative Quantum Systems},
  author = {Cui, Wei and Xi, Zai Rong and Pan, Yu},
  year = 2008,
  month = mar,
  journal = {Physical Review A},
  volume = {77},
  number = {3},
  pages = {032117},
  issn = {1050-2947, 1094-1622},
  doi = {10.1103/PhysRevA.77.032117},
  urldate = {2026-05-18},
  copyright = {http://link.aps.org/licenses/aps-default-license},
  langid = {english}
}

@article{darabiStochasticEnergeticsColloidal2023,
  title = {Stochastic Energetics of a Colloidal Particle Trapped in a Viscoelastic Bath},
  author = {Darabi, Farshad and Ferrer, Brandon R and {Gomez-Solano}, Juan Ruben},
  year = 2023,
  month = oct,
  journal = {New Journal of Physics},
  volume = {25},
  number = {10},
  pages = {103021},
  issn = {1367-2630},
  doi = {10.1088/1367-2630/acffed},
  urldate = {2026-08-21},
  langid = {english}
}

@article{debiossac_non-markovian_2022,
  title = {Non-{{Markovian Feedback Control}} and {{Acausality}}: {{An Experimental Study}}},
  shorttitle = {Non-{{Markovian Feedback Control}} and {{Acausality}}},
  author = {Debiossac, Maxime and Rosinberg, Martin Luc and Lutz, Eric and Kiesel, Nikolai},
  year = 2022,
  month = may,
  journal = {Physical Review Letters},
  volume = {128},
  number = {20},
  pages = {200601},
  issn = {0031-9007, 1079-7114},
  doi = {10.1103/PhysRevLett.128.200601},
  urldate = {2026-05-13},
  langid = {english}
}

@article{debiossac_thermodynamics_2020,
  title = {Thermodynamics of Continuous Non-{{Markovian}} Feedback Control},
  author = {Debiossac, Maxime and Grass, David and Alonso, Jose Joaquin and Lutz, Eric and Kiesel, Nikolai},
  year = 2020,
  month = mar,
  journal = {Nature Communications},
  volume = {11},
  number = {1},
  pages = {1360},
  publisher = {Nature Publishing Group},
  issn = {2041-1723},
  doi = {10.1038/s41467-020-15148-5},
  urldate = {2026-05-13},
  copyright = {2020 The Author(s)},
  langid = {english}
}

@article{denk_optical_1990,
  title = {Optical Measurement of Picometer Displacements of Transparent Microscopic Objects},
  author = {Denk, Winfried and Webb, Watt W.},
  year = 1990,
  month = jun,
  journal = {Applied Optics},
  volume = {29},
  number = {16},
  pages = {2382--2391},
  publisher = {Optica Publishing Group},
  issn = {2155-3165},
  doi = {10.1364/AO.29.002382},
  urldate = {2025-06-24},
  copyright = {\copyright{} 1990 Optical Society of America},
  langid = {english}
}

@misc{DryadDataObservation,
  title = {Dryad \textbar{} {{Data}}: {{Observation}} of Super-Ballistic {{Brownian}} Dynamics in Liquid},
  author = {Boynewicz, Jason and Thumann, Michael C. and Raizen, Mark G.},
  doi = {doi:10.5061/dryad.pvmcvdnz4},
  urldate = {2026-06-09},
  howpublished = {https://datadryad.org/dataset/doi:10.5061/dryad.pvmcvdnz4}
}

@article{duplat_superdiffusive_2013,
  title = {Superdiffusive Trajectories in {{Brownian}} Motion},
  author = {Duplat, J{\'e}r{\^o}me and Kheifets, Simon and Li, Tongcang and Raizen, Mark G. and Villermaux, Emmanuel},
  year = 2013,
  month = feb,
  journal = {Physical Review E},
  volume = {87},
  number = {2},
  pages = {020105},
  issn = {1539-3755, 1550-2376},
  doi = {10.1103/PhysRevE.87.020105},
  urldate = {2025-05-14},
  copyright = {http://link.aps.org/licenses/aps-default-license},
  langid = {english}
}

@article{einstein_uber_1905,
  title = {{\"Uber die von der molekularkinetischen Theorie der W\"arme geforderte Bewegung von in ruhenden Fl\"ussigkeiten suspendierten Teilchen}},
  author = {Einstein, Albert},
  year = 1905,
  journal = {Annalen der Physik},
  volume = {vol. 4, t. 17},
  urldate = {2025-06-23},
  langid = {ngerman}
}

@article{esposito_stochastic_2012,
  title = {Stochastic Thermodynamics under Coarse Graining},
  author = {Esposito, Massimiliano},
  year = 2012,
  month = apr,
  journal = {Physical Review E},
  volume = {85},
  number = {4},
  pages = {041125},
  publisher = {American Physical Society},
  doi = {10.1103/PhysRevE.85.041125},
  urldate = {2026-05-18}
}

@misc{ferrerFirstpassageTimeDistribution2026,
  title = {First-Passage Time Distribution of a {{Brownian}} Particle Harmonically Confined in a Viscoelastic Bath},
  author = {Ferrer, Brandon R. and {Gomez-Solano}, Juan Ruben},
  year = 2026,
  month = may,
  number = {arXiv:2605.25215},
  eprint = {2605.25215},
  primaryclass = {cond-mat.stat-mech},
  publisher = {arXiv},
  doi = {10.48550/arXiv.2605.25215},
  urldate = {2026-08-23},
  archiveprefix = {arXiv}
}

@article{flyvbjerg_error_1989,
  title = {Error Estimates on Averages of Correlated Data},
  author = {Flyvbjerg, H. and Petersen, H. G.},
  year = 1989,
  month = jul,
  journal = {The Journal of Chemical Physics},
  volume = {91},
  number = {1},
  pages = {461--466},
  issn = {0021-9606, 1089-7690},
  doi = {10.1063/1.457480},
  urldate = {2025-05-14},
  langid = {english}
}

@article{franosch_resonances_2011,
  title = {Resonances Arising from Hydrodynamic Memory in {{Brownian}} Motion},
  author = {Franosch, Thomas and Grimm, Matthias and Belushkin, Maxim and Mor, Flavio M. and Foffi, Giuseppe and Forr{\'o}, L{\'a}szl{\'o} and Jeney, Sylvia},
  year = 2011,
  month = oct,
  journal = {Nature},
  volume = {478},
  number = {7367},
  pages = {85--88},
  publisher = {Nature Publishing Group},
  issn = {1476-4687},
  doi = {10.1038/nature10498},
  urldate = {2025-06-23},
  copyright = {2011 Springer Nature Limited},
  langid = {english}
}

@article{ginot_barrier_2022,
  title = {Barrier Crossing in a Viscoelastic Bath},
  author = {Ginot, F{\'e}lix and Caspers, Juliana and Kr{\"u}ger, Matthias and Bechinger, Clemens},
  year = 2022,
  month = jan,
  journal = {Physical Review Letters},
  volume = {128},
  number = {2},
  eprint = {2108.13812},
  primaryclass = {cond-mat.soft},
  pages = {028001},
  issn = {0031-9007, 1079-7114},
  doi = {10.1103/PhysRevLett.128.028001},
  urldate = {2026-05-18},
  archiveprefix = {arXiv}
}

@article{ginot_energy_2025,
  title = {Energy Recuperation of Driven Colloids in Non-{{Markovian}} Baths},
  author = {Ginot, F{\'e}lix and Bechinger, Clemens},
  year = 2025,
  month = nov,
  journal = {Nature Communications},
  volume = {16},
  number = {1},
  pages = {10114},
  publisher = {Nature Publishing Group},
  issn = {2041-1723},
  doi = {10.1038/s41467-025-66191-z},
  urldate = {2026-05-20},
  copyright = {2025 The Author(s)},
  langid = {english}
}

@article{giona_dynamic_2025,
  title = {Dynamic Fluctuation-Dissipation Theory for Generalized {{Langevin}} Equations: {{Constructive}} Constraints, Stability, and Realizability},
  shorttitle = {Dynamic Fluctuation-Dissipation Theory for Generalized {{Langevin}} Equations},
  author = {Giona, Massimiliano and Procopio, Giuseppe and Pezzotti, Chiara},
  year = 2025,
  month = mar,
  journal = {Physical Review E},
  volume = {111},
  number = {3},
  pages = {034105},
  publisher = {American Physical Society},
  doi = {10.1103/PhysRevE.111.034105},
  urldate = {2025-07-14}
}

@article{gomez-solano_energy_2024,
  title = {Energy Fluctuations of a {{Brownian}} Particle Freely Moving in a Liquid},
  author = {{Gomez-Solano}, Juan Ruben},
  year = 2024,
  month = jul,
  journal = {Physica A: Statistical Mechanics and its Applications},
  volume = {646},
  pages = {129889},
  issn = {0378-4371},
  doi = {10.1016/j.physa.2024.129889},
  urldate = {2025-06-13}
}

@article{grabertMicrodynamicsTimeevolutionMacroscopic1977,
  title = {Microdynamics and Time-Evolution of Macroscopic Non-{{Markovian}} Systems},
  author = {Grabert, H. and Talkner, P. and H{\"a}nggi, P.},
  year = 1977,
  month = dec,
  journal = {Zeitschrift f\"ur Physik B Condensed Matter and Quanta},
  volume = {26},
  number = {4},
  pages = {389--395},
  issn = {0340-224X, 1434-6036},
  doi = {10.1007/BF01570749},
  urldate = {2026-06-06},
  copyright = {http://www.springer.com/tdm},
  langid = {english}
}

@article{grabertMicrodynamicsTimeevolutionMacroscopic1978,
  title = {Microdynamics and Time-Evolution of Macroscopic Non-{{Markovian}} Systems. {{II}}},
  author = {Grabert, H. and Talkner, P. and H{\"a}nggi, P. and Thomas, H.},
  year = 1978,
  month = sep,
  journal = {Zeitschrift f\"ur Physik B Condensed Matter and Quanta},
  volume = {29},
  number = {3},
  pages = {273--280},
  issn = {0340-224X, 1434-6036},
  doi = {10.1007/BF01321192},
  urldate = {2026-06-06},
  copyright = {http://www.springer.com/tdm},
  langid = {english}
}

@article{hammond_direct_2017,
  title = {Direct Measurement of the Ballistic Motion of a Freely Floating Colloid in {{Newtonian}} and Viscoelastic Fluids},
  author = {Hammond, Andrew P.},
  year = 2017,
  journal = {Physical Review E},
  volume = {96},
  number = {4},
  doi = {10.1103/PhysRevE.96.042606}
}

@article{hanggi_note_1978,
  title = {Note on Time Evolution of Non-{{Markov}} Processes},
  author = {Hanggi, P. and Thomas, H. and Grabert, H. and Talkner, P.},
  year = 1978,
  month = feb,
  journal = {Journal of Statistical Physics},
  volume = {18},
  number = {2},
  pages = {155--159},
  issn = {1572-9613},
  doi = {10.1007/BF01014306},
  urldate = {2026-05-06},
  langid = {english}
}

@article{hanggi_time_1977,
  title = {Time Evolution, Correlations, and Linear Response of Non-{{Markov}} Processes},
  author = {H{\"a}nggi, P. and Thomas, H.},
  year = 1977,
  month = mar,
  journal = {Zeitschrift f\"ur Physik B Condensed Matter},
  volume = {26},
  number = {1},
  pages = {85--92},
  issn = {1431-584X},
  doi = {10.1007/BF01313376},
  urldate = {2026-05-06},
  langid = {english}
}

@article{hinch_application_1975,
  title = {Application of the {{Langevin}} Equation to Fluid Suspensions},
  author = {Hinch, Edward John},
  year = 1975,
  journal = {Journal of Fluid Mechanics},
  volume = {72},
  number = {3},
  pages = {499--511},
  publisher = {Cambridge University Press},
  isbn = {1469-7645}
}

@article{hoang_experimental_2018,
  title = {Experimental Test of the Differential Fluctuation Theorem and a Generalized {{Jarzynski}} Equality for Arbitrary Initial States},
  author = {Hoang, Thai M. and Pan, Rui and Ahn, Jonghoon and Bang, Jaehoon and Quan, H. T. and Li, Tongcang},
  year = 2018,
  journal = {Physical review letters},
  volume = {120},
  number = {8},
  pages = {080602},
  publisher = {APS},
  isbn = {0031-9007}
}

@article{huang_direct_2011,
  title = {Direct Observation of the Full Transition from Ballistic to Diffusive {{Brownian}} Motion in a Liquid},
  author = {Huang, Rongxin and Chavez, Isaac and Taute, Katja M. and Luki{\'c}, Branimir and Jeney, Sylvia and Raizen, Mark G. and Florin, Ernst-Ludwig},
  year = 2011,
  month = jul,
  journal = {Nature Physics},
  volume = {7},
  number = {7},
  pages = {576--580},
  publisher = {Nature Publishing Group},
  issn = {1745-2481},
  doi = {10.1038/nphys1953},
  urldate = {2025-06-23},
  copyright = {2011 Springer Nature Limited},
  langid = {english}
}

@article{hynes_transient_1973,
  title = {Transient Initial Condition Effects for {{Brownian}} Particle Motion},
  author = {Hynes, James T.},
  year = 1973,
  month = oct,
  journal = {The Journal of Chemical Physics},
  volume = {59},
  number = {7},
  pages = {3459--3467},
  issn = {0021-9606},
  doi = {10.1063/1.1680503},
  urldate = {2026-05-06}
}

@article{jarzynskiFluctuationTheoremsAutonomous2025,
  title = {Fluctuation Theorems for Autonomous Work},
  author = {Jarzynski, Christopher and Deffner, Sebastian and Rahav, Saar},
  year = 2025,
  month = dec,
  journal = {Proceedings of the National Academy of Sciences},
  volume = {122},
  number = {51},
  pages = {e2524775122},
  issn = {0027-8424, 1091-6490},
  doi = {10.1073/pnas.2524775122},
  urldate = {2026-08-23},
  langid = {english}
}

@article{kubo_fluctuation-dissipation_1966,
  title = {The Fluctuation-Dissipation Theorem},
  author = {Kubo, R.},
  year = 1966,
  month = jan,
  journal = {Reports on Progress in Physics},
  volume = {29},
  number = {1},
  pages = {255},
  issn = {0034-4885},
  doi = {10.1088/0034-4885/29/1/306},
  urldate = {2025-06-24},
  langid = {english}
}

@article{langevin_sur_1908,
  title = {Sur La Th\'eorie Du Mouvement Brownien},
  author = {Langevin, Paul},
  year = 1908,
  journal = {CR Acad. Sci. Paris},
  volume = {146},
  number = {530-533},
  pages = {530}
}

@misc{leightonDecomposingNonMarkovianHistory2025,
  title = {Decomposing {{Non-Markovian History Dependence}}},
  author = {Leighton, Matthew P. and Lynn, Christopher W.},
  year = 2025,
  month = dec,
  number = {arXiv:2512.13933},
  eprint = {2512.13933},
  primaryclass = {cond-mat.stat-mech},
  publisher = {arXiv},
  doi = {10.48550/arXiv.2512.13933},
  urldate = {2026-06-06},
  archiveprefix = {arXiv}
}

@misc{leightonTractableModelTunable2025,
  title = {Tractable {{Model}} for {{Tunable Non-Markovian Dynamics}}},
  author = {Leighton, Matthew P. and Lynn, Christopher W.},
  year = 2025,
  month = dec,
  number = {arXiv:2512.13936},
  eprint = {2512.13936},
  primaryclass = {cond-mat.stat-mech},
  publisher = {arXiv},
  doi = {10.48550/arXiv.2512.13936},
  urldate = {2026-06-09},
  archiveprefix = {arXiv}
}

@article{li_brownian_2013,
  title = {Brownian Motion at Short Time Scales},
  author = {Li, Tongcang and Raizen, Mark G.},
  year = 2013,
  journal = {Annalen der Physik},
  volume = {525},
  number = {4},
  pages = {281--295},
  issn = {1521-3889},
  doi = {10.1002/andp.201200232},
  urldate = {2025-05-14},
  langid = {english}
}

@article{li_measurement_2010,
  title = {Measurement of the {{Instantaneous Velocity}} of a {{Brownian Particle}}},
  author = {Li, Tongcang and Kheifets, Simon and Medellin, David and Raizen, Mark G.},
  year = 2010,
  month = jun,
  journal = {Science},
  volume = {328},
  number = {5986},
  pages = {1673--1675},
  publisher = {American Association for the Advancement of Science},
  doi = {10.1126/science.1189403},
  urldate = {2025-05-29}
}

@article{london_forcevelocity_1977,
  title = {Force--Velocity Cross Correlations and the {{Langevin}} Equation},
  author = {London, Robert E.},
  year = 1977,
  month = jan,
  journal = {The Journal of Chemical Physics},
  volume = {66},
  number = {2},
  pages = {471--479},
  issn = {0021-9606},
  doi = {10.1063/1.433965},
  urldate = {2025-06-11}
}

@misc{loos_universal_2024,
  title = {Universal Symmetry of Optimal Control at the Microscale},
  author = {Loos, Sarah A. M. and Monter, Samuel and Ginot, Felix and Bechinger, Clemens},
  year = 2024,
  month = mar,
  number = {arXiv:2311.00470},
  eprint = {2311.00470},
  primaryclass = {cond-mat.soft},
  publisher = {arXiv},
  doi = {10.48550/arXiv.2311.00470},
  urldate = {2026-05-18},
  archiveprefix = {arXiv}
}

@article{lutz_fractional_2001,
  title = {Fractional {{Langevin}} Equation},
  author = {Lutz, Eric},
  year = 2001,
  month = oct,
  journal = {Physical Review E},
  volume = {64},
  number = {5},
  pages = {051106},
  issn = {1063-651X, 1095-3787},
  doi = {10.1103/PhysRevE.64.051106},
  urldate = {2025-06-05},
  copyright = {http://link.aps.org/licenses/aps-default-license},
  langid = {english}
}

@article{madsen_ultrafast_2021,
  title = {Ultrafast Viscosity Measurement with Ballistic Optical Tweezers},
  author = {Madsen, Lars S. and Waleed, Muhammad and Casacio, Catxere A. and Terrasson, Alex and Stilgoe, Alexander B. and Taylor, Michael A. and Bowen, Warwick P.},
  year = 2021,
  month = may,
  journal = {Nature Photonics},
  volume = {15},
  number = {5},
  pages = {386--392},
  publisher = {Nature Publishing Group},
  issn = {1749-4893},
  doi = {10.1038/s41566-021-00798-8},
  urldate = {2025-05-29},
  copyright = {2021 The Author(s), under exclusive licence to Springer Nature Limited},
  langid = {english}
}

@misc{mainardi_fractional_2008,
  title = {The {{Fractional Langevin Equation}}: {{Brownian Motion Revisited}}},
  shorttitle = {The {{Fractional Langevin Equation}}},
  author = {Mainardi, Francesco and Pironi, Paolo},
  year = 2008,
  month = jun,
  number = {arXiv:0806.1010},
  eprint = {0806.1010},
  primaryclass = {math-ph},
  publisher = {arXiv},
  doi = {10.48550/arXiv.0806.1010},
  urldate = {2026-05-11},
  archiveprefix = {arXiv}
}

@article{mckinley_transient_2009,
  title = {Transient Anomalous Diffusion of Tracer Particles in Soft Matter},
  author = {McKinley, Scott A. and Yao, Lingxing and Forest, M. Gregory},
  year = 2009,
  month = nov,
  journal = {Journal of Rheology},
  volume = {53},
  number = {6},
  pages = {1487--1506},
  issn = {0148-6055, 1520-8516},
  doi = {10.1122/1.3238546},
  urldate = {2026-05-18},
  langid = {english}
}

@article{mo_highly_2019,
  title = {Highly {{Resolved Brownian Motion}} in {{Space}} and in {{Time}}},
  author = {Mo, Jianyong and Raizen, Mark G.},
  year = 2019,
  month = jan,
  journal = {Annual Review of Fluid Mechanics},
  volume = {51},
  number = {1},
  pages = {403--428},
  issn = {0066-4189, 1545-4479},
  doi = {10.1146/annurev-fluid-010518-040527},
  urldate = {2025-05-14},
  langid = {english}
}

@article{mo_testing_2015,
  title = {Testing the {{Maxwell-Boltzmann}} Distribution Using {{Brownian}} Particles},
  author = {Mo, Jianyong and Simha, Akarsh and Kheifets, Simon and Raizen, Mark G.},
  year = 2015,
  month = jan,
  journal = {Optics Express},
  volume = {23},
  number = {2},
  pages = {1888},
  issn = {1094-4087},
  doi = {10.1364/OE.23.001888},
  urldate = {2025-05-14},
  copyright = {https://doi.org/10.1364/OA\_License\_v1\#VOR-OA},
  langid = {english}
}

@article{murugaExtractionWorkHidden2026,
  title = {The Extraction of Work from Hidden Degrees of Freedom},
  author = {Muruga, Lokesh and Ginot, Felix and Loos, Sarah A. M. and Bechinger, Clemens},
  year = 2026,
  month = oct,
  journal = {Nature Physics},
  issn = {1745-2481},
  doi = {10.1038/s41567-026-03442-w}
}

@incollection{noauthor_entropy_2005,
  title = {Entropy, {{Relative Entropy}}, and {{Mutual Information}}},
  author = {Cover, Thomas M. and Thomas, Joy A.},
  booktitle = {Elements of {{Information Theory}}},
  year = 2005,
  pages = {13--55},
  publisher = {John Wiley \& Sons, Ltd},
  doi = {10.1002/047174882X.ch2},
  urldate = {2026-05-08},
  chapter = {2},
  isbn = {978-0-471-74882-3},
  langid = {english}
}

@article{nyquist_thermal_1928,
  title = {Thermal {{Agitation}} of {{Electric Charge}} in {{Conductors}}},
  author = {Nyquist, H.},
  year = 1928,
  journal = {Physical Review},
  volume = {32},
  number = {1},
  pages = {110--113},
  doi = {10.1103/PhysRev.32.110}
}

@article{perrin_mouvement_1909,
  title = {Mouvement Brownien et R\'ealit\'e Mol\'eculaire},
  author = {Perrin, Jean},
  year = 1909,
  journal = {Annales de chimie et de Physique},
  volume = {18},
  pages = {5--114}
}

@misc{pezzottiFluidparticleInteractionsFluctuationdissipation2024,
  title = {Fluid-Particle Interactions and Fluctuation-Dissipation Relations {{II}} -- {{Gaussianity}} and {{Gaussianity}} Breaking},
  author = {Pezzotti, Chiara and Giona, Massimiliano and Procopio, Giuseppe},
  year = 2024,
  month = dec,
  number = {arXiv:2412.19167},
  eprint = {2412.19167},
  primaryclass = {cond-mat.stat-mech},
  publisher = {arXiv},
  doi = {10.48550/arXiv.2412.19167},
  urldate = {2026-08-27},
  archiveprefix = {arXiv}
}

@article{procopio_modal_2023,
  title = {Modal {{Representation}} of {{Inertial Effects}} in {{Fluid}}--{{Particle Interactions}} and the {{Regularity}} of the {{Memory Kernels}}},
  author = {Procopio, Giuseppe and Giona, Massimiliano},
  year = 2023,
  month = mar,
  journal = {Fluids},
  volume = {8},
  number = {3},
  pages = {84},
  publisher = {Multidisciplinary Digital Publishing Institute},
  issn = {2311-5521},
  doi = {10.3390/fluids8030084},
  urldate = {2025-07-26},
  copyright = {http://creativecommons.org/licenses/by/3.0/},
  langid = {english}
}

@article{quevedo_emergent_2024,
  title = {Emergent Transient Time Crystal from a Fractional {{Langevin}} Equation with White and Colored Noise},
  author = {Quevedo, D. S. and Verstraten, R. C. and Morais Smith, C.},
  year = 2024,
  month = nov,
  journal = {Physical Review A},
  volume = {110},
  number = {5},
  pages = {052208},
  issn = {2469-9926, 2469-9934},
  doi = {10.1103/PhysRevA.110.052208},
  urldate = {2026-05-11},
  langid = {english}
}

@article{rebentrost_optimal_2009,
  title = {Optimal {{Control}} of a {{Qubit Coupled}} to a {{Non-Markovian Environment}}},
  author = {Rebentrost, P. and Serban, I. and {Schulte-Herbr{\"u}ggen}, T. and Wilhelm, F. K.},
  year = 2009,
  month = mar,
  journal = {Physical Review Letters},
  volume = {102},
  number = {9},
  pages = {090401},
  issn = {0031-9007, 1079-7114},
  doi = {10.1103/PhysRevLett.102.090401},
  urldate = {2026-05-18},
  copyright = {http://link.aps.org/licenses/aps-default-license},
  langid = {english}
}

@article{reich_exploiting_2015,
  title = {Exploiting {{Non-Markovianity}} for {{Quantum Control}}},
  author = {Reich, Daniel M. and Katz, Nadav and Koch, Christiane P.},
  year = 2015,
  month = jul,
  journal = {Scientific Reports},
  volume = {5},
  number = {1},
  pages = {12430},
  publisher = {Nature Publishing Group},
  issn = {2045-2322},
  doi = {10.1038/srep12430},
  urldate = {2026-05-13},
  copyright = {2015 The Author(s)},
  langid = {english}
}

@article{sandev_langevin_2014,
  title = {Langevin Equation for a Free Particle Driven by Power Law Type of Noises},
  author = {Sandev, Trifce and Tomovski, {\v Z}ivorad},
  year = 2014,
  month = jan,
  journal = {Physics Letters A},
  volume = {378},
  number = {1-2},
  pages = {1--9},
  issn = {03759601},
  doi = {10.1016/j.physleta.2013.10.038},
  urldate = {2025-06-12},
  langid = {english}
}

@article{strasberg_non-markovianity_2019,
  title = {Non-{{Markovianity}} and Negative Entropy Production Rates},
  author = {Strasberg, Philipp and Esposito, Massimiliano},
  year = 2019,
  month = jan,
  journal = {Physical Review E},
  volume = {99},
  number = {1},
  pages = {012120},
  publisher = {American Physical Society},
  doi = {10.1103/PhysRevE.99.012120},
  urldate = {2026-05-18}
}

@article{sutherland_lxxv_1905,
  title = {{{LXXV}}. {{{\emph{A}}}}{\emph{ Dynamical Theory of Diffusion for Non-Electrolytes and the Molecular Mass of Albumin}}},
  author = {Sutherland, William},
  year = 1905,
  month = jun,
  journal = {The London, Edinburgh, and Dublin Philosophical Magazine and Journal of Science},
  volume = {9},
  number = {54},
  pages = {781--785},
  issn = {1941-5982, 1941-5990},
  doi = {10.1080/14786440509463331},
  urldate = {2025-06-26},
  langid = {english}
}

@article{svoboda_direct_1993,
  title = {Direct Observation of Kinesin Stepping by Optical Trapping Interferometry},
  author = {Svoboda, Karel and Schmidt, Christoph F. and Schnapp, Bruce J. and Block, Steven M.},
  year = 1993,
  month = oct,
  journal = {Nature},
  volume = {365},
  number = {6448},
  pages = {721--727},
  publisher = {Nature Publishing Group},
  issn = {1476-4687},
  doi = {10.1038/365721a0},
  urldate = {2025-06-23},
  copyright = {1993 Springer Nature Limited},
  langid = {english}
}

@misc{thumann_fractal_2026,
  title = {The Fractal Dimension of {{Brownian}} Dynamics in Liquids},
  author = {Thumann, Michael C. and Boynewicz, Jason and Procopio, Giuseppe and Giona, Massimiliano and Raizen, Mark G.},
  year = 2026,
  month = may,
  number = {arXiv:2605.16252},
  eprint = {2605.16252},
  primaryclass = {cond-mat.stat-mech},
  publisher = {arXiv},
  doi = {10.48550/arXiv.2605.16252},
  urldate = {2026-05-18},
  archiveprefix = {arXiv}
}

@article{vladimirsky_hydrodynamical_1945,
  title = {Hydrodynamical Theory of Translational {{Brownian}} Motion},
  author = {Vladimirsky, V. and Terletzky, Y. A.},
  year = 1945,
  journal = {Zh. Eksp. Teor. Fiz},
  volume = {15},
  pages = {258--263}
}

@article{wang_linear_1996,
  title = {Linear Oscillators Driven by {{Gaussian}} Colored Noise: Crossovers and Probability Distributions},
  shorttitle = {Linear Oscillators Driven by {{Gaussian}} Colored Noise},
  author = {Wang, Ke-Gang and Masoliver, Jaume},
  year = 1996,
  month = oct,
  journal = {Physica A: Statistical Mechanics and its Applications},
  volume = {231},
  number = {4},
  pages = {615--630},
  issn = {0378-4371},
  doi = {10.1016/0378-4371(96)00125-2},
  urldate = {2026-02-20}
}

@article{watson_rotational_2022,
  title = {Rotational Optical Tweezers for Active Microrheometry within Living Cells},
  author = {Watson, Mark L. and Brown, Darren L. and Stilgoe, Alexander B. and Stow, Jennifer L. and {Rubinsztein-Dunlop}, Halina},
  year = 2022,
  month = sep,
  journal = {Optica},
  volume = {9},
  number = {9},
  pages = {1066--1072},
  publisher = {Optica Publishing Group},
  issn = {2334-2536},
  doi = {10.1364/OPTICA.468713},
  urldate = {2026-05-15},
  copyright = {\copyright{} 2022 Optica Publishing Group},
  langid = {english}
}

@article{zhang_learning_2025,
  title = {Learning and Forecasting Open Quantum Dynamics with Correlated Noise},
  author = {Zhang, Xinfang and Wu, Zhihao and White, Gregory A. L. and Xiang, Zhongcheng and Hu, Shun and Peng, Zhihui and Liu, Yong and Zheng, Dongning and Fu, Xiang and Huang, Anqi and Poletti, Dario and Modi, Kavan and Wu, Junjie and Deng, Mingtang and Guo, Chu},
  year = 2025,
  month = jan,
  journal = {Communications Physics},
  volume = {8},
  number = {1},
  pages = {29},
  publisher = {Nature Publishing Group},
  issn = {2399-3650},
  doi = {10.1038/s42005-025-01944-2},
  urldate = {2026-05-18},
  copyright = {2025 The Author(s)},
  langid = {english}
}

@misc{zhengMemoryHiddenResponse2026,
  title = {The {{Memory Hidden}} in {{Response Fluctuations}}: {{Trajectory-Level Fluctuation-Response Theory}} and {{Inequalities}} for {{Non-Markovian Jump Dynamics}}},
  shorttitle = {The {{Memory Hidden}} in {{Response Fluctuations}}},
  author = {Zheng, Jiming and Lu, Zhiyue},
  year = 2026,
  month = aug,
  number = {arXiv:2608.20328},
  eprint = {2608.20328},
  primaryclass = {cond-mat.stat-mech},
  publisher = {arXiv},
  doi = {10.48550/arXiv.2608.20328},
  urldate = {2026-08-26},
  archiveprefix = {arXiv},
  langid = {english}
}

@article{zwanzig_hydrodynamic_1970,
  title = {Hydrodynamic {{Theory}} of the {{Velocity Correlation Function}}},
  author = {Zwanzig, Robert and Bixon, Mordechai},
  year = 1970,
  month = nov,
  journal = {Physical Review A},
  volume = {2},
  number = {5},
  pages = {2005--2012},
  issn = {0556-2791},
  doi = {10.1103/PhysRevA.2.2005},
  urldate = {2025-06-24},
  copyright = {http://link.aps.org/licenses/aps-default-license},
  langid = {english}
}
\appendix
\begin{widetext}
\section{Further calculations}
\label{calculations}
Here, we document some further details necessary to acquire the results in Section \ref{section2}. We derive the result when conditioned on an arbitrary number of past velocities. Note that the conditional variance for Gaussian random variables $A$ and $B$ correlated with our velocity time series takes the form

\begin{equation}
    \sigma\left[ A B|v_0, v_1, ...,v_N\right]= \langle AB \rangle  - \left[ \begin{pmatrix}
        \langle A v_0 \rangle & \langle A v_1 \rangle &...&\langle A v_N \rangle  \\
        \langle B v_0 \rangle & \langle B v_1 \rangle &...&\langle B v_N \rangle
    \end{pmatrix} \mathcal{V}^{-1}
    \begin{pmatrix}
        \langle A v_0 \rangle &\langle B v_0\rangle \\
         \langle A v_1 \rangle &\langle B v_1\rangle \\
         ... & ... \\
          \langle A v_N \rangle &\langle B v_N\rangle \\
    \end{pmatrix} \right]_{01} ,
\end{equation}
where the $_{01}$ subscript emphasizes we are interested in the cross correlation between $A$ and $B$. As a result of matrix algebra, we can write
\begin{equation}
    \sigma \left[ A B|v_0, v_1, ...,v_N\right] = \langle AB \rangle - \sum_{i=0}^N\sum_{j=0}^N \langle A v_i \rangle \langle B v_j\rangle \mathcal{V}^{-1}_{ij} .
\end{equation}
Now, the variation around the future mean trajectory is determined by $\sigma \left[ R_{eff}(t_1)R_{eff}(t_2)\right] \equiv \sigma \left[(R(t_1) +H(t_1))(R(t_2) + H(t_2))\right]$, which consists of 4 terms. Thus,
\begin{multline}
    \sigma \left[R_{eff}(t_1)R_{eff}(t_2)|v_0, v_1, ...,v_N \right] = \langle R(t_1)R(t_2)\rangle\\ - \sum_{i=0}^N\sum_{j=0}^N \mathcal{V}^{-1}_{ij}\left[ \langle R(t_1) v_i \rangle \langle R(t_2) v_j \rangle +\langle R(t_1) v_i \rangle \langle H(t_2) v_j \rangle +\langle H(t_1) v_i \rangle \langle R(t_2) v_j \rangle +\langle H(t_1) v_i \rangle \langle H(t_2) v_j \rangle \right] .
\end{multline}
The key to reducing the expression inside the sum is of course the thermal-velocity function. By direct application of this identity, we find
\begin{multline}
     \langle R(t_1) v_i \rangle \langle R(t_2) v_j \rangle +\langle R(t_1) v_i \rangle \langle H(t_2) v_j \rangle +\langle H(t_1) v_i \rangle \langle R(t_2) v_j \rangle +\langle H(t_1) v_i \rangle \langle H(t_2) v_j \rangle = \\ \langle R(t_1)v_i\rangle \left( -\int_{-\infty}^0 h(t_2 - \tau_j)C_{vv}(|\tau_j - t_j|)d\tau_j+\int_{-\infty}^{t_j}h(t_2 - \tau_j)C_{vv}(|\tau_j - t_j|)d\tau_j\right) \\
     +\langle H(t_1)v_i\rangle \left( -\int_{-\infty}^0 h(t_2 - \tau_j)C_{vv}(|\tau_j - t_j|)d\tau_j+\int_{-\infty}^{t_j}h(t_2 - \tau_j)C_{vv}(|\tau_j - t_j|)d\tau_j\right) .
\end{multline}
Combining the integrals gives
\begin{multline}
         \langle R(t_1) v_i \rangle \langle R(t_2) v_j \rangle +\langle R(t_1) v_i \rangle \langle H(t_2) v_j \rangle +\langle H(t_1) v_i \rangle \langle R(t_2) v_j \rangle +\langle H(t_1) v_i \rangle \langle H(t_2) v_j \rangle = \\
         -\left( \langle R(t_1)v_i \rangle +\langle H(t_1) v_i\rangle\right)\int_{t_j}^0 h(t_2 - \tau_j)C_{vv}(|\tau_j - t_j|)d\tau_j.
\end{multline}
Finally, applying the same combination scheme on the $t_1$ terms gives a second integral from $t_1$ to $0$. The resulting expression for the fluctuations around the mean when conditioned on multiple velocities is then

\begin{multline}
    \label{many_fluc}
    \sigma \left[R_{eff}(t_1)R_{eff}(t_2)|v_0, v_1, ...,v_N \right] = \langle R(t_1)R(t_2)\rangle \\-\sum_{i=0}^N\sum_{j=0}^N \mathcal{V}^{-1}_{ij}\int_{t_i}^0d\tau_i\int_{t_j}^0d\tau_j h(t_1 - \tau_i)h(t_2 -\tau_j)C_{vv}(|t_i - \tau_i|)C_{vv}(|t_j - \tau_j|) .
\end{multline}
This is of course in agreement with the expression in the main text with our proper definition of $\Phi(t, t^\star)$. Note since any term with $i$ or $j$ equal to $0$ involves an integral over a domain of $0$ measure, we are free to begin our indexing at $0$ or $1$. This is in line with Kubo's work that conditioning on just the initial velocity yields a thermal force with equilibrium statistical properties. 
We can accomplish the same calculation on the first moment on the effective thermal force as well. We see that
\begin{equation}
    \langle R_{eff}(t)| v_0, v_1, ...,v_n\rangle = \sum_{i=0}^N\sum_{j=0}^N v_i \mathcal{V}^{-1}_{ij} \left[ \langle R(t) v(t_j)\rangle + \langle H(t) v(t_j)\rangle \right] .
\end{equation}

Since
\begin{equation}
    \langle R(t) v(-t^\star)\rangle + \langle H(t) v(-t^\star)\rangle = -\int_{-t^\star}^0 h(t-\tau)C_{vv}(t^\star+\tau)d\tau ,
\end{equation}
we find that
\begin{equation}
    \label{many_mean}
     \langle R_{eff}(t)| v_0, v_1, ...,v_n\rangle = -\sum_{i=0}^N\sum_{j=0}^N v_i \mathcal{V}^{-1}_{ij}\int_{t_j}^0 h(t-\tau)C_{vv}(|t_j-\tau|)d\tau .
\end{equation}
Eq. \ref{many_fluc} and \ref{many_mean} then define the statistics for the future motion conditioned on an arbitrary number of past velocities. 
\section{Single Exponential Mode}
\label{exp_mode_analysis}
\subsection{Calculations}
As an example, we explicitly calculate the multiple conditioning results in the case our bath is described by a single exponential mode such that
\begin{align}
    m\ddot{x} &= -\int_{-\infty}^t Ae^{-(t-t')/\mathcal{T}}\dot{x}(t')dt' +R(t), \\
    \langle R(t)&R(t')\rangle = Ak_BTe^{-a|t-t'|/\mathcal{T}} .
\end{align}
We can find the velocity autocorrelation function in the Laplace domain as
\begin{equation}
    \langle \tilde{v}(s) v(0)\rangle = k_BT\frac{1}{ms+\frac{A}{s+1/\mathcal{T}}}.
\end{equation}
Which, after inversion into the time domain yields
\begin{align}
    C_{vv}(t) &= \frac{k_BT \left(m \left(-e^{t \left(-\frac{\mathcal{M}}{2 m T}-\frac{1}{2 \mathcal{T}}\right)}\right)+m e^{t \left(\frac{\mathcal{M} }{2 m \mathcal{T}}-\frac{1}{2
   \mathcal{T}}\right)}+\mathcal{M}  e^{t \left(-\frac{\mathcal{M} }{2 m \mathcal{T}}-\frac{1}{2 \mathcal{T}}\right)}+\mathcal{M}  e^{t \left(\frac{\mathcal{M} }{2 m \mathcal{T}}-\frac{1}{2 \mathcal{T}}\right)}\right)}{2
   m \mathcal{M}},\\
   \mathcal{M} &\equiv \sqrt{m \left(m-4 A \mathcal{T}^2\right)} .
\end{align}
Then it follows that
\begin{equation}
    \int_{-\tau}^0 Ae^{-(t-t')/\mathcal{T}} C_{vv}(t'+\tau)dt' = \frac{2A}{\mathcal{M} }  k_B T\mathcal{T} e^{-\frac{2 t+\tau }{2 \mathcal{T}}} \sinh \left(\frac{\mathcal{M}  \tau }{2 m \mathcal{T}}\right).
\end{equation}
We define the useful function
\begin{equation}
    \Omega(t, \tau) \equiv \int_0^t B(t-t')\int_{-\tau}^0 Ae^{-(t'-t'')/\mathcal{T}} C_{vv}(t''+\tau)dt''dt'.
\end{equation}
Which, for our single exponential mode, takes the form
\begin{equation}
   \Omega(t, \tau) =-\frac{k_BT\mathcal{T}}{M^2}\left(m \left(e^{\frac{\mathcal{M} t}{m \mathcal{T}}}-1\right)+\mathcal{M} \left(e^{\frac{\mathcal{M} t}{m \mathcal{T}}}-2 e^{\frac{t (m+\mathcal{M})}{2 m \mathcal{T}}}+1\right)\right) e^{-\frac{m (t+\tau )+\mathcal{M} t}{2 m \mathcal{T}}} \sinh
   \left(\frac{\mathcal{M} \tau }{2 m \mathcal{T}}\right).
\end{equation}
With the analytical form of $\Omega$, it is straightforward to calculate conditional quantities with the machinery outlined in the main text. For example, the mean trajectory for $v(0)=0$, $v(-t^\star)=v^\star$,
\begin{equation}
\label{omega_power}
    \langle x(t) |v(0)=0, v(-t^\star)=v^\star\rangle = -\frac{v^\star C_{vv}(0) }{C_{vv}^2(0) - C^2_{vv}{(t^\star)}}\Omega(t, t^\star).
\end{equation}

\subsection{Simulation}
\label{sim_details}
The simulation of GLEs is often accomplished with a suitable Markovian embedding of the non-Markovian dynamics. We choose this alternate route for access to both $R(t)$ and $H(t)$ individually. In a typical Markovian embedding approach, the non-Markovian statistics are generated by coupling between the probe particle and a set of auxiliary stochastic variables. In this case, the clean delineation between $R(t)$ and $H(t)$ is not present; whereas in the approach outlined above, because $R(t)$ is generated independently of the rest of the simulation, we have direct access to both $R(t)$ and $H(t)$ to study the interplay between them. Since we are interested in the direct GLE representation as opposed to these alternative modal Markovian embeddings, we simulate the GLE without applying a Markovian embedding. To do so, we must numerically track the value of the convolution of the past velocity with the memory kernel and directly simulate a stochastic process with the correct autocorrelation properties for $R(t)$. To accomplish the former, we calculate the convolution recursively such that
\begin{equation}
    H(t_{i+1}) = (H(t_i)+Av(t_i)\delta t)e^{-\delta t/\mathcal{T} },
\end{equation}
To accomplish the latter, we apply the following recursive process. We sample from a normal distribution with mean and variance set by the previous points. The mean and variance are set by the previous $N$ points such that $N \delta t >\mathcal{T}$. For the results in the text, we ensure $N = 5 \mathcal{T}$ such that we consider the effect of points up to $5$ correlation times in the past. Then, we again recursively define the mean and standard deviation via

\begin{align}
    \langle R(t_{n})\rangle &= \sum_{i=1}^{N}\sum_{j=1}^{N} A k_BT e^{-i\delta t/\mathcal{T}}\mathcal{R}_{ij}^{-1} R(t_{n-j}),\\
    \sigma^2[R(t_{n})] &= \sum_{i=1}^{N}\sum_{j=1}^{N}(A k_BT)^2  e^{-i\delta t/\mathcal{T}}\mathcal{R}_{ij}^{-1} e^{-j\delta t/\mathcal{T}}.
\end{align}

Where $\mathcal{R}$ is a covariance matrix for the thermal force defined such that
\begin{equation}
    \mathcal{R}_{ij} = \langle R(i\delta t)R(j\delta t)\rangle.
\end{equation}
\begin{figure}
    \includegraphics{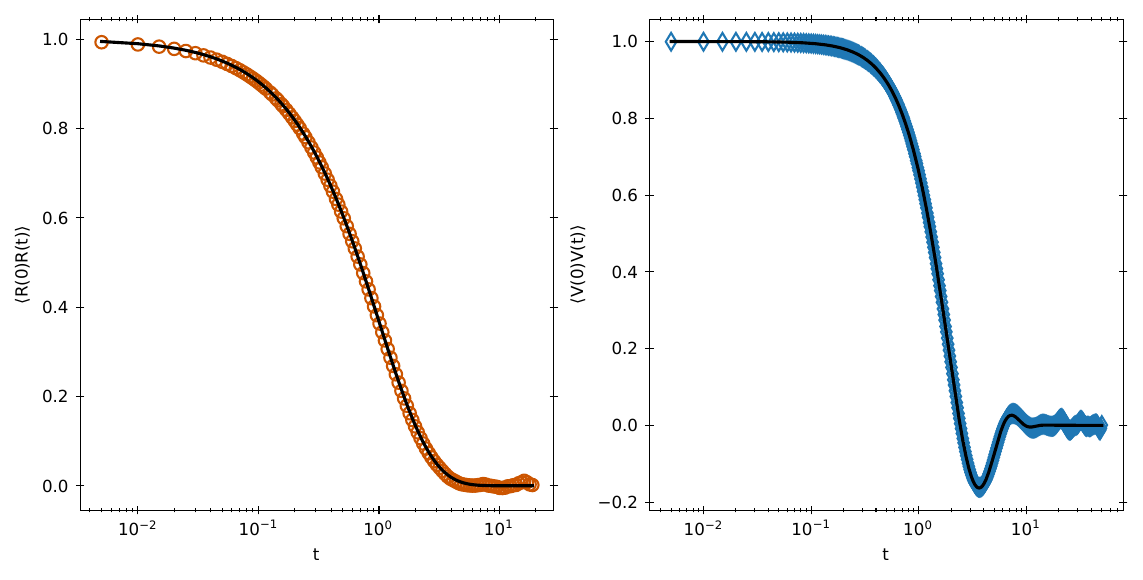}
    \caption{Simulation performance for a GLE governed by a single exponential mode. Left: demonstration of generation of a thermal force with exponential autocorrelation. The circles correspond to the autocorrelation function of the simulated $R(t)$ time series while the solid line corresponds to the desired autocorrelation function. Right: demonstration of the VACF for the equilibrium trajectory of the particle. Blue diamonds are values extracted from simulation, black line is the theoretical prediction.} 
    \label{R_exp_auto}
\end{figure}

The disadvantage of this method is its computational cost. For each new data point, we must perform $\mathcal{O}(N^2)$ calculations to update the new conditional mean. For longer-lived memory kernels, the size of $N$ can limit the utility of this method. Since the above calculation relies on at least $N$ previous data points, we first generate $N$ independent random numbers with $0$ mean and a variance of $Ak_BT$. In Fig. \ref{R_exp_auto}, we plot the autocorrelation function of a time series for $R(t)$ generated with this method. Note to avoid effects from the initiation and ramp up of memory, we drop the first $5N$ generated points in our sequence of $R(t)$. This same procedure is followed for all simulations presented. The dynamics are then determined from the calculated $R(t_i)$ by the simple finite time step Euler scheme:
\begin{align}
    x(t_{i+1}) &= x(t_i) + v(t_i)\delta t, \\
    v(t_{i+1}) &= v(t_i) +\delta t(R(t_{i})-H(t_i)),
\end{align}
where we use $\delta t = t_{i+1} - t_i$ set to $5 \times 10^{-3}$. To test the model, we compute the VACF from a simulated time series and compare it to the theoretical prediction; the result can be seen in Fig. \ref{R_exp_auto}. To extract out our conditional ensembles, we simulate long trajectories. Then, we step through the time series and isolate relevant trajectories. For the mean trajectory presented in Fig. \ref{exponential_fig}, this means isolating all moments in time $t^*$ where $|v(t^*)| \leq 0.05$ and $|v(t^* - 1)+0.5| \leq 0.05$. For the mutual information, we can use every point in our trajectory as the mutual information is independent of the value of $v(t^*)$ and $v(t^* - 1)$. In this case, we calculate $\langle R_{eff}(t)| v(t^*),v(t^* - 1)\rangle $ for each point in our time series and then look at the fluctuations around the predicted value at every point. For both methods, we average four million extracted trajectories to get the results in Fig. \ref{exponential_fig}.

\section{Hydrodynamic Brownian motion theory}
\label{hydro_theory}
The theory for a Brownian particle in a Newtonian incompressible fluid and a harmonic trap was first derived through utilization of the Laplace transform by Clercx and Schram \cite{clercx_brownian_1992}. The hGLE, expressed in the Laplace domain, takes the form 
\begin{equation}
    \tilde x(s)\left(Ms^2 + \gamma s+\gamma\sqrt{\tau_f s^3} +K\right) =  x(0)\left(Ms +\gamma +\gamma \sqrt{\tau_f s}\right) + M v(0) -  \tilde{R}(s) \, .
\end{equation}
The proper inverse Laplace transform yields
\begin{equation}
\label{x_solution}
x(t) = Mx(0)A(t)+Mv(0)B(t)+\gamma x(0)B(t) + \gamma \sqrt{\tau_f}x(0)D(t) +\int_{0}^{t}B(t-t')R(t')dt' \, ,
\end{equation}
Where $A(t)$, $B(t)$, and $D(t)$ are functions defined in \cite{clercx_brownian_1992} as

\begin{equation}
A(t) = \frac{1}{M} \sum_{i=1}^{4} 
\frac{q_i^3 \, e^{q_i^2 t} \, \operatorname{erfc}(q_i \sqrt{t})}
{\displaystyle\prod_{j=1, j \ne i}^{4} (q_i - q_j)} 
\end{equation}
\begin{equation}
B(t) = \frac{1}{M} \sum_{i=1}^{4} 
\frac{q_i \, e^{q_i^2 t} \, \operatorname{erfc}(q_i \sqrt{t})}
{\displaystyle\prod_{j=1, j \ne i}^{4} (q_i - q_j)} 
\end{equation}

\begin{equation}
D(t) = \frac{1}{M} \sum_{i=1}^{4} 
\frac{q_i^2 \, e^{q_i^2 t} \, \operatorname{erfc}(q_i \sqrt{t})}
{\displaystyle\prod_{j=1, j \ne i}^{4} (q_i - q_j)} \, .
\end{equation}
Here the $q$ are the roots of the polynomial
\begin{equation}
    Ms^2 + \gamma\tau_fs^{3/2}+\gamma s+K \, .
\end{equation}

\section{Numerical calculation of conditional theory}
\FloatBarrier
To acquire theoretical curves for multiple conditioned hydrodynamic Brownian motion, we must numerically calculate curves for 
\begin{equation}
    \Omega^h(t, t^\star) = \int_0^tB(t - t')\Phi^h(t', -t^\star)dt' .
\end{equation}
This is accomplished by a series of two nested numerical integrations. First, we calculate $\Phi^h(t, -t^\star)$ for the desired $t^\star$ and on a grid of values of $t$. We then feed in this numerical value into our definition of $\Omega^h$ to build the desired numerical curves. Once $\Omega^h$ is calculated, we get theoretical trajectories in an analogous way to Eq. \ref{omega_power}. We accomplish both sets of numerical integration using the scipy.integrate.simpson() function in python with a time step of $10^{-9.5} $ s. To confirm the time step is sufficient for this calculation, we repeat the integration for several different time steps. The results can be found in Fig. \ref{int_num_tests}. As evident in these numerical tests, as the time step decreases, the numerical value converges. For the chosen time step of $10^{-9.5}$ s, we see reasonably good convergence onto the line calculated for a smaller time step of $10^{-10}$ s, with the two agreeing to within $2.2$\% everywhere and converging to the same value for larger values of $t$. While a smaller time step will yield better convergence, we limit the size due to computational costs. Furthermore, at these short times, the assumption of incompressibility breaks down and an application of a compressible model would be required for finer analysis.

\begin{figure}
    \includegraphics[scale=0.8]{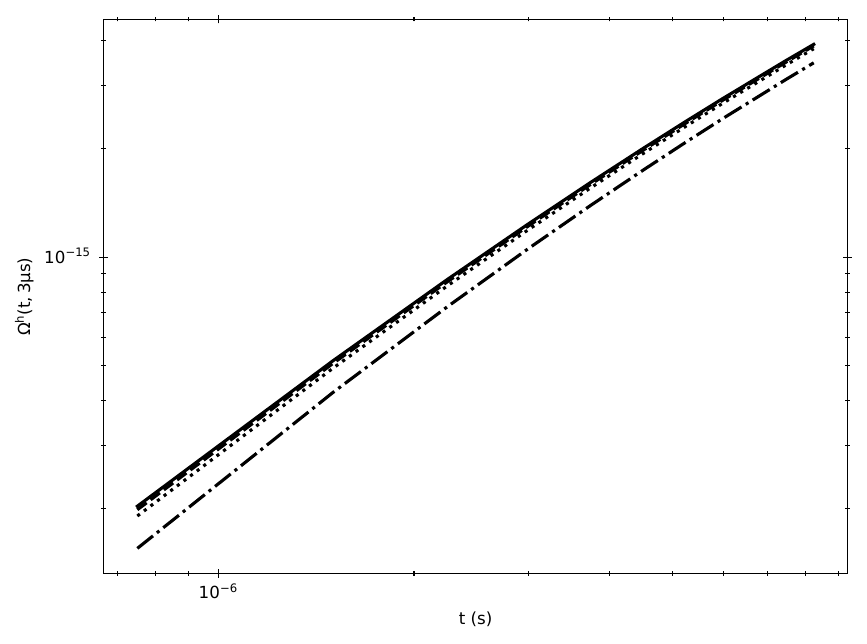}
    \label{int_num_tests}
    \caption{Calculation of $\Omega^h(t, 3 \mu s)$ for different time steps in the numerical integration. The dot-dashed line uses a time step of $10^{-8}$ s, the dotted line uses $10^{-9}$ s, the dashed line $10^{-9.5}$ s, and the solid line $10^{-10}$ s.}

\end{figure}

\end{widetext}

\end{document}